\documentclass[preprintnumbers,aps,prl,twocolumn,superscriptaddress]{revtex4-2}

\usepackage{amsmath,amssymb,dsfont}
\usepackage{graphicx}
\usepackage{xcolor}
\usepackage{tikz}
\usetikzlibrary{patterns,arrows.meta,calc,decorations.pathmorphing,positioning,shapes.geometric}
\usepackage[colorlinks=true,linkcolor=blue!60!black,citecolor=blue!60!black,urlcolor=blue!60!black]{hyperref}

\newcommand{\eps}{\epsilon}
\newcommand{\dd}{\mathrm{d}}

\usepackage[normalem]{ulem}
\newcommand{\step}[1]{\textit{\uline{#1}}}
\newcommand{\sect}[1]{\par\vspace{0.9\baselineskip plus 2pt}{\centering\textsc{#1}\par}\nopagebreak\vspace{0.15\baselineskip}\noindent\ignorespaces}
\begin{document}

\preprint{MPP-2026-255}

\title{UNICA: Bootstrapping Feynman Integrals from Differential Equations}

\author{Johannes M. Henn}
\affiliation{Max-Planck-Institut f\"ur Physik, Boltzmannstra\ss e 8, 85748 Garching, Germany}

\begin{abstract}
Differential equations fix the kinematic dependence of Feynman integrals but leave boundary constants free. Computing these is a bottleneck. Our algorithm, UNICA, obtains them from the exponents allowed at singular points. No canonical basis is needed. For 245 new nonplanar three-loop integrals for vector-boson pair production, one line fixes all but the normalization; analyticity alone leaves 33 constants. We also treat two-loop integrals with six particles and with two masses. In most tests UNICA is faster than AMFlow, and much faster for known equations.
\end{abstract}

\maketitle

\sect{Introduction}
How much of a Feynman integral do its differential equations (DEs) already determine? Feynman integrals of a given family are linear combinations of $N$ basis integrals, also called master
integrals, and these satisfy $N$ linear first-order DEs in the kinematic
variables~\cite{Kotikov:1991pm,Bern:1993kr,Remiddi:1997ny,Gehrmann:1999as,Henn:2013pwa}. In state-of-the-art calculations the DEs are derived by integration-by-parts
reduction~\cite{Chetyrkin:1981qh,Laporta:2000dsw}, for which powerful methods and codes exist~\cite{Argeri:2007up,Henn:2014qga,Weinzierl:2022eaz,Badger:2023eqz}. The solutions form a space of dimension $N$, and selecting the Feynman integrals in it takes $N$ boundary constants. With DEs now available for ever larger families, obtaining these constants has become a bottleneck. Numerical solutions face it too: solving the DE along a line by series expansions is
cheap~\cite{Pozzorini:2005ff,Lee:2017qql,Moriello:2019yhu,Hidding:2020ytt,Armadillo:2022ugh,Liu:2022chg,Prisco:2025wqs}, but needs a starting value, which can be expensive to obtain.

The Feynman integrals are special solutions: at many singular points of the DE they are analytic, and at the others, including thresholds, dimensional regularization restricts their exponents. Analyticity, i.e.\ the absence of unphysical singularities, often called regularity, is a standard source of boundary
constants~\cite{Gehrmann:1999as,Gehrmann:2000zt,Gehrmann:2001ck,Henn:2013tua}.
The restriction on the exponents~\cite{Henn:2013nsa,Chicherin:2018mue,Henn:2020lye} is less widely known; it is crucial in cases where analyticity provides only partial or no
information. For massless three-loop four-particle integrals it fixed all boundary constants up to the normalization~\cite{Henn:2020lye}, with a canonical DE and a basis of ultraviolet-finite integrals. So far the condition has been applied case by case. The main open question is how to apply it to DEs that are not canonical.

We answer this question, and we provide a practical and efficient numerical implementation. We extend the exponent condition to an arbitrary basis, and we give an algorithm, UNICA (Unique Feynman integrals from Consistency and Analyticity), that imposes it at a fixed value of the dimension. No knowledge of special functions is needed. The algorithm combines the conditions from all singular points into one linear system and computes the allowed boundary values. For a new family of 245 nonplanar three-loop integrals, the DE on a single line and one elementary integral determine all others.

The method requires only a DE. We demonstrate it for integrals with three loops, with six external particles, and with several masses, including new families. For most benchmarks of Table~\ref{tab:times} it needs less time than AMFlow~\cite{Liu:2017jxz,Liu:2022chg,Huang:2026rjb}.

\begin{figure*}[t]
\centering
\begin{tikzpicture}[scale=0.97,font=\footnotesize,line cap=butt,line join=round,mkc/.style={circle,fill=black,draw=black,line width=0.5pt,inner sep=0pt,minimum size=3.4pt},mko/.style={circle,fill=white,draw=black,line width=0.5pt,inner sep=0pt,minimum size=3.4pt}]
\definecolor{ucurve}{HTML}{5B6068}\definecolor{ugreen}{HTML}{12806A}\definecolor{ufill}{HTML}{BFD3EC}
\input{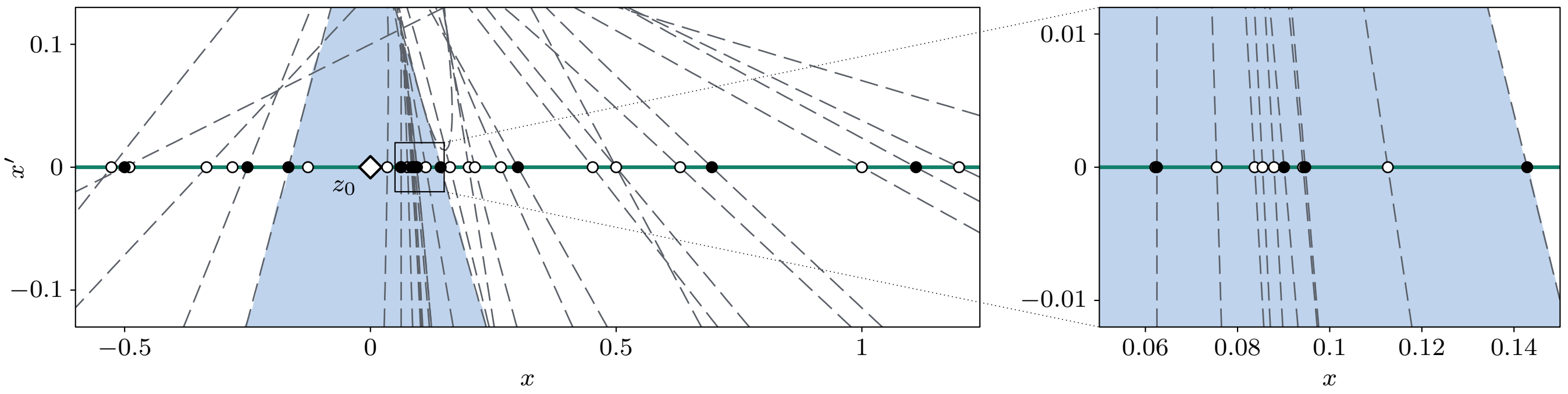}
\end{tikzpicture}
\caption{A line $z(x)$ (green) through a Euclidean base point $z_0$ (open diamond), for a three-loop nonplanar family for the production of two vector bosons. The plane is spanned by the line and a second direction $x'$. Dashed: singular curves of the DE. Shaded in blue: Euclidean region. Filled circles: the singular points on the line that give conditions. Open circles: singular points that give none. The path passes the singular points as shown in Fig.~\ref{fig:paths}. The right panel magnifies the framed region.}
\label{fig:plane}
\end{figure*}

\sect{Differential equations and their singular points}
We consider the $N$ basis integrals $I$ of a family in $D=4-2\eps$ dimensions, as functions of the
kinematic variables $z$, that is, the Lorentz invariants and the squared masses. On a line $z(x)=z_0+x\,v$ through a base point $z_0$ (Fig.~\ref{fig:plane}), they satisfy
\begin{equation}
\label{eq:de}
\frac{\dd I}{\dd x}=A(x,\eps)\,I ,
\end{equation}
with a matrix $A$ that is rational in $x$ and $\eps$. Such a system exists and has regular singular points only~\cite{Henn:2014qga,Lee:2014ioa,Weinzierl:2022eaz}. Feynman integrals satisfy holonomic systems of linear DEs~\cite{Kashiwara:1976zza}; the system also follows from the finite number of basis integrals~\cite{Smirnov:2010hn}. A singular point is regular if the solutions grow at most like a power there. For Feynman integrals this can be derived from known theorems~\cite{Nilsson:1965,Deligne:1970}.

Let $x_k$ be a singular point of $A$ and $y=x-x_k$. Near $y=0$ the integrals are sums of terms
\begin{equation}
\label{eq:local}
y^{\,b+a\eps}\,\log^p y\;\bigl(c_0+c_1y+c_2y^2+\dots\bigr) ,
\end{equation}
with rational numbers $a$ and $b$, an integer $p\ge0$, and coefficients $c_i$ that depend on the boundary constants. The exponents $b+a\eps$ follow from the DE. If $A$ has a simple pole at $x_k$, they are the eigenvalues of its residue, up to additive integers. For Feynman integrals they are linear in $\eps$, because each exponent belongs to a scaling region of the parametric representation~\cite{Henn:2014qga,Beneke:1997zp,Jantzen:2011nz}.

Up to a factor that does not depend on the kinematics, a Feynman integral is, in parametric form,
\begin{equation}
\label{eq:param}
I=\int\Bigl[\prod_e \dd\alpha_e\,\alpha_e^{\nu_e-1}\Bigr]\,\frac{U^{\,n-(L+1)D/2}}{(F-i0)^{\,n-LD/2}} ,
\end{equation}
integrated over $\alpha_e\ge0$ with $\sum_e\alpha_e=1$. Here $L$ is the number of loops, $\nu_e$ are the propagator powers and $n$ their sum, and $U$ and $F$ are
the Symanzik polynomials of the graph. The kinematics enters only through $F$, which is linear in $z$. Integrals with numerators are combinations of
such integrals with raised powers in shifted dimensions~\cite{Tarasov:1996br}. For linear propagators see Appendix~\ref{app:ext}.

We use the following terms. The \textit{Euclidean region} is the interior of the set of real $z$ with $F>0$ for all positive $\alpha_e$~\cite{Sturmfels:2025wpg}. The integrals are real and analytic there. Outside it, they are defined by Feynman's $i0$ prescription~\cite{Hannesdottir:2022bmo} in Eq.~\eqref{eq:param}; we call this the \textit{physical sheet}. A \textit{threshold} is a singular point of the integrals themselves. A singular point is called \textit{finite} if $x_k\neq\infty$.

\sect{Analyticity and exponent conditions}
Two properties of Feynman integrals become linear conditions on the boundary constants.

\textit{Property 1 (analyticity condition).} Assume that no coefficient of $F$ vanishes at a real singular point $x_k$. The integrals are analytic at $x_k$ if
\begin{itemize}
\item[(i)] $x_k$ lies in the interior of the Euclidean region, or
\item[(ii)] the Landau equations~\cite{Landau:1959fi} have no solution at $x_k$: neither $F$ nor its restriction to any face of its Newton polytope has a
critical point at positive $\alpha_e$. The faces account for the endpoint singularities of dimensional regularization~\cite{Fevola:2023kaw}.
\end{itemize}
See Refs.~\cite{Karplus:1959zz,Eden:1966dnq,Mizera:2021icv,Fevola:2023fzn,Berghoff:2022mqu,Dlapa:2023cvx}. Case (i) requires a Euclidean region, case (ii) the propagators. We do not use further constraints on sequential discontinuities~\cite{Hannesdottir:2022xki,Hannesdottir:2024hke}.

\textit{Property 2 (exponent condition).} Let $\eps<0$ be generic, and let $x_k$ be a finite real singular point. On the physical sheet, the integrals have no term~\eqref{eq:local} with $a>0$. Their terms with $a=0$ have no logarithm and no fractional power~\footnote{The basis elements may be normalized with square roots. A square root that vanishes at $x_k$ is divided out before the condition is imposed.}. Terms with $a<0$ are allowed. They describe thresholds and infrared singularities.

Infrared singularities become weaker when the dimension is raised, that is, when $\eps$ becomes more negative. A term~\eqref{eq:local} with $a>0$ becomes more singular instead, and one with $a=0$ does not change. Neither can be an infrared singularity. For canonical integrals this idea was used in Refs.~\cite{Henn:2013nsa,Chicherin:2018mue}. The basis integrals there have no ultraviolet divergences, and $\eps<0$ regulates the infrared ones. The kinematics does not affect the ultraviolet behavior. The integrals therefore stay finite at a singular point, and a term $y^{a\eps}$ with $a>0$, which would diverge, is absent.

This argument carries over to an arbitrary basis, because only the part $a\eps$ of the exponent matters. A change of basis is rational in $z$ and $\eps$: it can shift $b$ by integers, but it cannot change $a$. It is therefore enough that near $x_k$ there is one basis with $b=0$ whose integrals are finite for $\eps<0$. One can also argue without a special basis. In Eq.~\eqref{eq:param} the kinematics enters only through $(F/U)^{LD/2-n}$, where $F/U$ is bounded and linear in $z$. When $\eps\to-\infty$ this power grows, and an integral without ultraviolet divergences has more and more continuous derivatives at every real point; the other integrals are combinations of such integrals~\cite{Panzer:2014gra,vonManteuffel:2014qoa}. A term with $a>0$ becomes more singular instead, whatever the value of $b$. Its coefficient, which is meromorphic in $\eps$, therefore vanishes. Large $|\eps|$ has also been used to derive DEs~\cite{Mizera:2019vvs,Brunello:2026vij}.

\begin{figure}[t]
\centering
\begin{tikzpicture}[font=\footnotesize,line cap=round,>=Stealth]
\definecolor{ugreen}{HTML}{12806A}\definecolor{ublue}{HTML}{1F5FA8}\definecolor{ufill}{HTML}{DCE6F2}
\fill[pattern=north east lines,pattern color=black!55] (-1.25,-0.1) rectangle (1.35,0.1);
\draw[->] (-3.9,0)--(4.1,0) node[below=1pt] {${\rm Re}\,x$};
\draw[ugreen,line width=1.3pt] (0,0)--(1.72,0) arc[start angle=180,end angle=0,radius=0.23]--(2.72,0) arc[start angle=180,end angle=0,radius=0.23]--(3.6,0);
\draw[ugreen,line width=1.3pt] (0,0)--(-1.62,0) arc[start angle=0,end angle=-180,radius=0.23]--(-2.72,0) arc[start angle=0,end angle=-180,radius=0.23]--(-3.6,0);
\draw[ublue,line width=1.3pt,dash pattern=on 3.2pt off 2.4pt] (0,0)--(0.84,0.98);
\foreach \x in {1.95,2.95,-1.85,-2.95} \fill[black] (\x,0) circle (2pt);
\node[rectangle,draw=ublue,fill=white,line width=0.8pt,inner sep=0pt,minimum size=4.6pt] at (0.9,1.05) {}; \node[right] at (0.98,1.05) {complex singular point};
\node[diamond,draw=black,fill=white,line width=0.7pt,inner sep=0pt,minimum size=6.5pt] at (0,0) {}; \node[below=3pt] at (0,0) {$x=0$};
\node at (-0.75,0.3) {Euclidean};
\node at (2.5,0.48) {above}; \node at (-2.4,-0.5) {below};
\end{tikzpicture}
\caption{Paths in the complex $x$ plane from a Euclidean base point $x=0$ (open diamond). Solid line: real singular points (filled circles) are passed above the axis for $x>0$ and below it for $x<0$. Dashed line: a singular point at complex $x$ (open square) is reached directly. Hatched: Euclidean region.}
\label{fig:paths}
\end{figure}
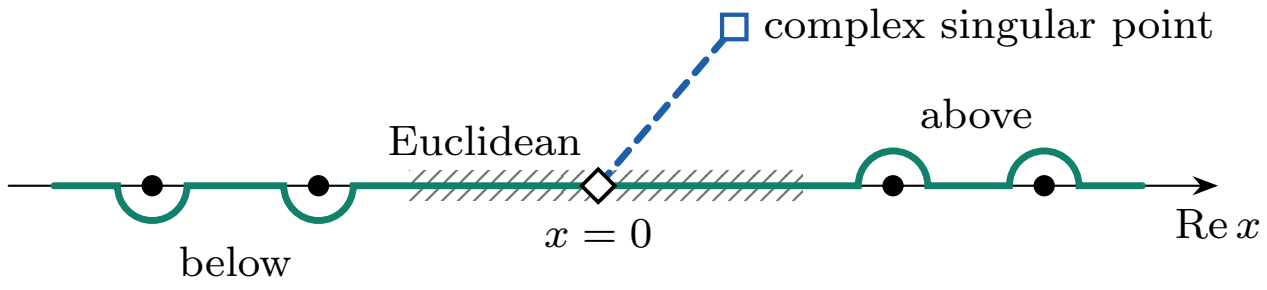

Property 2 refers to the physical sheet. We must therefore reach each singular point along an admissible path (Fig.~\ref{fig:paths}). On a straight line through a Euclidean base point $z_0$ we have $F=F_0+x\,F_1$ with $F_0>0$, while the sign of $F_1$ depends on the $\alpha_e$. The prescription $F-i0$ matters only where $F\le0$. For $x>0$ this requires $F_1<0$, so that $x+i0$ gives $F-i0$; for $x<0$ it requires $F_1>0$, and $x-i0$ gives $F-i0$. The path therefore passes the singular points above the real axis for $x>0$ and below it for $x<0$, and this rule is the same for all integrals. For complex $x$, $F_0+x\,F_1$ is never zero or negative. The integrals are thus analytic in the upper and in the lower half-plane, and at singular points of the DE with complex $x$ one may even impose the analyticity condition. Property 2 also holds if $z_0$ is not Euclidean, but one path need not be admissible for all integrals~\cite{Henn:2019rgj,Henn:2020lye}. The problem is absent if one starts at a complex point where $F$ cannot vanish, as we do for the six-particle integrals below. We leave real base points in physical regions~\cite{Chicherin:2018old} for later.

\sect{The UNICA algorithm}
The input is the DE, in all variables or on chosen lines, at a rational value $\eps_0<0$, and a base point $z_0$ in the Euclidean region. Nothing else is needed: the program does not have to know which integrals it is solving. The output is the number of boundary constants that Property 2 leaves free, and the corresponding solutions $I(z_0)$.

Two further inputs are optional. If the propagators of the family are given, the criteria of Property 1 can be tested, and the analyticity condition is imposed
where they hold. If the values of some integrals are known, typically products of Gamma functions, they fix the normalization. The steps are as follows.

\step{Step 1: Choose lines and find their singular points.} The program proposes lines $z_0+x\,v$ with integer $v$ whose singular points are real and well separated. The singular points $x_k$ are the poles of $A$ on the line; the integrals need not be singular there. One starts with a single line. If Step~5 leaves too many free constants, one adds another line through the same $z_0$. Our examples use one to three.

\step{Step 2: Solve the DE from the base point to each singular point.} The DE is solved by Taylor expansions around a sequence of points on a path from $x=0$ to
a point at distance $r$ from $x_k$, here written $x_k+r$, with a small radius $r$; each expansion is used well inside its circle of convergence. The path passes the other singular points as in Fig.~\ref{fig:paths}. This defines the transport matrix $T_k$,
\begin{equation}
\label{eq:transport}
I(x_k+r)=T_k\,I(z_0) .
\end{equation}

\begin{figure*}[t]
\centering
\begin{tikzpicture}[line width=0.8pt,font=\small,line cap=round,
  off/.style={line width=2.1pt},
  wl/.style={double,double distance=1.3pt},
  gl/.style={decorate,decoration={snake,amplitude=1.1pt,segment length=4.6pt}},
  heavy/.style={line width=2.1pt},
  halo/.style={white,line width=4.5pt,line cap=butt}]
\begin{scope}[xshift=2.6cm,yshift=-0.05cm,scale=0.95]
  \coordinate (T) at (0,1.25); \coordinate (B) at (0,-1.25);
  \coordinate (a1) at (-1.05,0.62); \coordinate (a2) at (-1.05,-0.62);
  \coordinate (b1) at (1.05,0.62); \coordinate (b2) at (1.05,-0.62);
  \coordinate (c1) at (0,0.42); \coordinate (c2) at (0,-0.42);
  \draw (T)--(a1)--(a2)--(B)--(b2)--(b1)--cycle;
  \draw (T)--(B);
  \draw[halo] (0.8,0.265)--(1.3,0.14); \draw[halo] (-0.8,-0.265)--(-1.3,-0.14);
  \draw (c1)--(1.7,0.04); \draw (c2)--(-1.7,-0.04);
  \draw (a1)--++(-0.55,0.32); \draw (a2)--++(-0.55,-0.32);
  \draw (b1)--++(0.55,0.32); \draw (b2)--++(0.55,-0.32);
  \node at (0,-1.92) {(a)};
\end{scope}
\begin{scope}[xshift=6.45cm,yshift=-0.2cm,scale=0.9]
  \draw (0.5,1.1)--(1.5,-1.1); \draw[halo] (0.89,0.24)--(1.11,-0.24); \draw (1.5,1.1)--(0.5,-1.1);
  \draw (2.5,1.1)--(2.5,-1.1);
  \draw[heavy] (-0.1,1.1)--(3.1,1.1);
  \draw[heavy,black!45] (-0.1,-1.1)--(3.1,-1.1);
  \node at (1.5,-1.87) {(b)};
\end{scope}
\begin{scope}[xshift=13.0cm,yshift=-0.05cm,scale=0.92]
  \coordinate (v0) at (-1.55,0.8); \coordinate (v1) at (-1.55,-0.8); \coordinate (v4) at (-0.55,0.8); \coordinate (v5) at (-0.55,-0.8);
  \coordinate (v6) at (0.55,0.8); \coordinate (v7) at (0.55,-0.8); \coordinate (v2) at (1.55,-0.8); \coordinate (v3) at (1.55,0.8);
  \draw (v0)--(v4)--(v6)--(v3); \draw (v1)--(v5)--(v7)--(v2);
  \draw (v0)--(v5); \draw[halo] ($(v1)!0.35!(v4)$)--($(v1)!0.65!(v4)$); \draw (v1)--(v4);
  \draw (v2)--(v6); \draw[halo] ($(v3)!0.35!(v7)$)--($(v3)!0.65!(v7)$); \draw (v3)--(v7);
  \draw[off] (v0)--++(-0.42,0.34); \draw[off] (v2)--++(0.42,-0.34);
  \draw (v1)--++(-0.42,-0.34); \draw (v3)--++(0.42,0.34);
  \node at (0,-1.98) {(c)};
\end{scope}
\end{tikzpicture}
\caption{Integral families studied. (a) Two-loop nonplanar six-particle integrals. (b) Two-loop nonplanar integrals for the scattering of two particles of different masses (thick black and gray lines). (c) Three-loop nonplanar integrals for the production of two vector bosons (thick legs: off-shell).}
\label{fig:graphs}
\end{figure*}
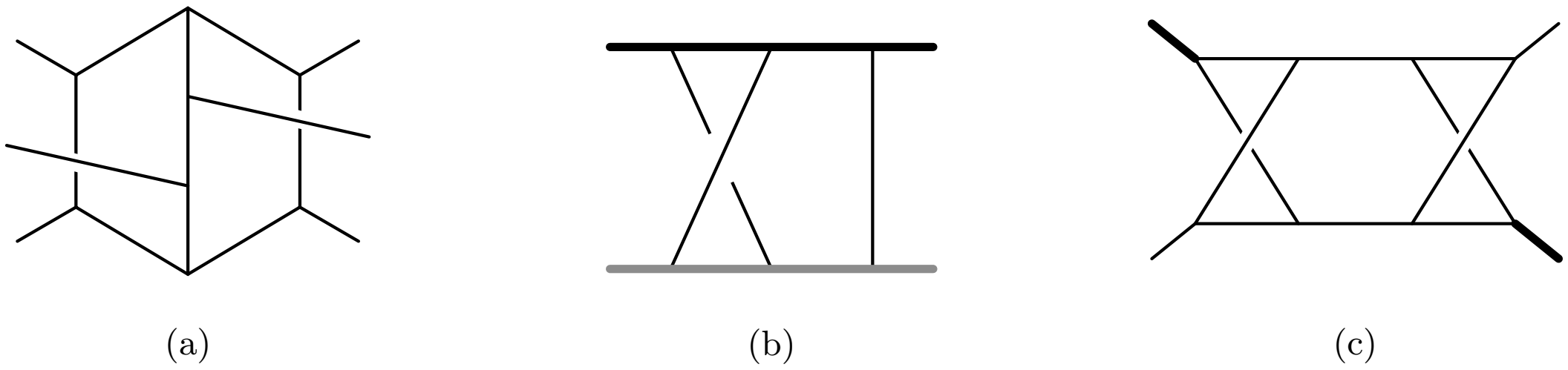

\step{Step 3: Solve the DE around the singular point.} Continuing the solution along the circle $y=r\,e^{i\varphi}$, $0\le\varphi\le2\pi$, defines the
local monodromy matrix $M_k$,
\begin{equation}
\label{eq:monomat}
I\big|_{\varphi=2\pi}=M_k\,I\big|_{\varphi=0} .
\end{equation}
On the terms~\eqref{eq:local} its eigenvalues are
\begin{equation}
\label{eq:mono}
\mu=e^{2\pi i\,(b+a\eps_0)} .
\end{equation}
This also holds in the presence of logarithms: $M_k$ then cannot be diagonalized, but its eigenvalues are the same.

For small $\eps_0$ the phase of $\mu$ lies close to that of a root of unity, which gives the fractional part of $b$; the small difference gives $a$. The integer part of $b$ is not needed.

The part of the solution with given exponents is obtained with the projector~\cite{Kato:1966}
\begin{equation}
\label{eq:proj}
P_{a,b}=\frac{1}{2\pi i}\oint_{|\zeta-\mu|=\rho}\dd\zeta\,(\zeta\mathds{1}-M_k)^{-1} ,
\end{equation}
where the contour encloses only $\mu$. It acts on the vector $I(x_k+r)=T_k\,I(z_0)$ and keeps the terms~\eqref{eq:local} with this value of $\mu$, including their logarithms.

\step{Step 4: Impose the conditions.} Property 2 forbids all terms with $a>0$,
\begin{equation}
\label{eq:cond}
P_{a,b}\,T_k\,I(z_0)=0 \qquad\text{for } a>0 .
\end{equation}
For $a=0$ it forbids fractional powers, $P_{0,b}\,T_k\,I(z_0)=0$ for non-integer $b$, and logarithms:
\begin{equation}
\label{eq:condlog}
(M_k-\mathds{1})\,P_{0,0}\,T_k\,I(z_0)=0 .
\end{equation}
Where Property 1 applies, all projections other than $P_{0,0}$ vanish as well.
The relations from all points and lines form a linear system,
\begin{equation}
\label{eq:system}
C\,I(z_0)=0 .
\end{equation}

\step{Step 5: Count the free constants.} The number of free constants is $N$ minus the rank of $C$. We determine the rank by a singular value decomposition: conditions that are not independent give singular values that vanish to working precision. In our examples these are at least 30 orders of magnitude smaller than the others. Without a clear gap, one increases the precision.

\step{Step 6 (optional): Verify the result.} The computation can be done a second time, with higher working precision and half the radius $r$, so that all intermediate
numbers differ. The number of digits on which the two results agree estimates the precision.

\step{Step 7 (optional): Expand in $\eps$.} The result so far is the vector $I(z_0)$ at $D=4-2\eps_0$. The coefficients of the Laurent expansion around $\eps=0$ follow from the values at several $\eps_0$ by a fit~\cite{Liu:2022chg}.

Appendices~\ref{app:impl}--\ref{app:bubble} give the implementation, extensions and a one-loop example.

\sect{Results}
As a state-of-the-art benchmark we first applied the algorithm to the most complicated three-loop family for the production of a Higgs boson and a jet, whose computation was completed only recently~\cite{DiVita:2014pza,Henn:2023vbd,Gehrmann:2024tds,Gehrmann:2026mln}. This family, shown in Fig.~\ref{fig:bench}(b), has 371 basis integrals. The exponent condition leaves five constants, which we fix from elementary integrals, and all 371 values agree with the published ones.

\begin{table*}[t]
\renewcommand{\arraystretch}{1.12}
\begin{tabular}{|l|c|c|r|c|r|r|r|r|r|}
\hline
 & & & & & \multicolumn{3}{c|}{UNICA} & & \\
\cline{6-8}
Family of integrals & Loops & Prop. & $N$ & Var. & Reduction & Solving & Total & AMFlow & Ratio\\
\hline
Hexagon, six off-shell legs, Fig.~\ref{fig:bench}(g) & 1 & 6 & 57 & 15 & 12 s & 4.4 min & 4.6 min & 5.5 min & 1.2\\
Nonplanar, two different masses, Fig.~\ref{fig:graphs}(b)$^\ast$ & 2 & 7 & 95 & 4 & 20 s & 34 s & 54 s & 23 min & 26\\
Nonplanar, Higgs plus jet~\cite{Frellesvig:2019byn}, Fig.~\ref{fig:bench}(c) & 2 & 7 & 86 & 4 & 29 s & 2.2 min & 2.7 min & 2.9 min & 1.1\\
Planar, top-quark pair plus $Z$~\cite{Chawdhry:2026zou}, Fig.~\ref{fig:bench}(d) & 2 & 8 & 133 & 7 & 4.1 min & 8.0 min & 12 min & 22 min & 1.8\\
Nonplanar, two off-shell legs, Fig.~\ref{fig:bench}(a)$^\ast$ & 3 & 10 & 123 & 4 & 8.4 min & 31 s & 8.9 min & 68 min & 7.6\\
Planar, two off-shell legs~\cite{CankoPozzoli:2025}, Fig.~\ref{fig:bench}(e) & 3 & 10 & 150 & 4 & 7.4 min & 2.1 min & 9.5 min & 116 min & 12\\
Nonplanar, two off-shell legs, Fig.~\ref{fig:bench}(f)$^\ast$ & 3 & 10 & 195 & 4 & 13 min & 3.2 min & 17 min & 109 min & 6.6\\
\hline
\end{tabular}
\caption{Elapsed time for all $N$ basis integrals of a family, at one kinematic point and $\eps=-7/113$, for a goal of 30 digits. Each program used eight cores of an AMD EPYC 9754. Asterisk: new integrals. ``Prop.'': maximal number of propagators. ``Var.'': number of kinematic variables. ``Reduction'': derivation of the DE on the chosen lines, for a given basis. ``Solving'': UNICA, starting from the DE. ``Total'': their sum. ``Ratio'': AMFlow/Total. The AMFlow~2.0 time includes its own reductions. All reductions use Kira and finite-field methods~\cite{vonManteuffel:2014ixa,Peraro:2016wsq,Peraro:2019svx}. For each program we show the faster of FireFly~\cite{Klappert:2020aqs} and Ratracer~\cite{Magerya:2022hvj}.}
\label{tab:times}
\end{table*}

Figure~\ref{fig:graphs} shows three further applications.

\step{Two-loop six-particle integrals, see Fig.~\ref{fig:graphs}(a).} We consider the largest family of Ref.~\cite{Liu:2026bml}, with 569 basis integrals and eight variables, and use its published canonical DE. There is no Euclidean region for four-dimensional external momenta. We therefore start from a complex point at which the invariants of all channels have a positive imaginary part. As long as this holds, $F$ cannot vanish, and the integrals are analytic, even at singular points of the DE. This analyticity alone fixes everything but the normalization. We tested this with two dedicated implementations, one order by order in $\eps$ and one at finite $\eps$. The results agree with each other and with the published values~\cite{Liu:2026bml}.

\step{Two-loop nonplanar integrals for the scattering of two massive particles, see Fig.~\ref{fig:graphs}(b).} The masses $m_1$ and $m_2$ differ, as in muon-electron scattering with the full dependence on both masses. Known are a subset of the planar integrals with both masses~\cite{Heller:2021gun} and numerical values of the top-sector integral at single points~\cite{Binoth:2003ak,Borinsky:2023jdv}. We reproduce the value of Ref.~\cite{Borinsky:2023jdv} within its relative uncertainty of $7\times 10^{-4}$. The complete family is new, to our knowledge. It has
95 basis integrals and four variables; for $m_1=m_2$ it reduces to the 52 integrals of Ref.~\cite{Delto:2023kqv}. We derived the DE with
Kira~\cite{Lange:2025fba} and Ratracer~\cite{Magerya:2022hvj}. The base point $(s,t,m_1^2,m_2^2)=(14/3,-3,1,25/9)$ lies in the Euclidean region. The conditions from one line, on which only $s$ varies, leave one constant, which two tadpoles fix through their product.

\step{Three-loop nonplanar integrals for the production of two vector bosons, see Fig.~\ref{fig:graphs}(c).} They are needed at third order in the strong coupling, for different boson masses, and generalize the benchmark above, which has one massive leg. At two loops the integrals for this process are known~\cite{Henn:2014lfa,Caola:2014lpa,Papadopoulos:2014hla}. At three loops
the planar integrals are known~\cite{Canko:2024ara,CankoPozzoli:2025}; the nonplanar ones are new. Here we present one family with 245 basis integrals and four variables. We used Kira to derive the DE on the line of Fig.~\ref{fig:plane}, through $(m_3^2,m_4^2,s_{12},s_{23})=(-1,-2,-1,-3/2)$ with direction $(5,2,7,3)$. At $\eps=-1/1000$, ten of its 37 real singular points give conditions, 442 in total. They leave one constant, which we fix from one elementary integral, a product of three one-loop bubbles. For comparison, analyticity alone leaves 33 constants.

\sect{Comparison with other methods}
AMFlow~\cite{Liu:2017jxz,Liu:2022chg,Huang:2026rjb} solves a DE in an auxiliary mass, starting at infinity. Tropical Monte Carlo integration, as in feyntrop~\cite{Borinsky:2020rqs,Borinsky:2023jdv}, requires neither reduction nor DE. Both programs agree with our results at finite $\eps$ in all cases tested, to their numerical accuracy. For the 245 integrals of Fig.~\ref{fig:graphs}(c), AMFlow gave 222 values, for up to eight propagators; 18 of the remaining 23 we checked with feyntrop.

Table~\ref{tab:times} compares run times with AMFlow. UNICA uses the DE of the integrals themselves, which is often available already. AMFlow needs a more complicated DE in an auxiliary mass, and its time includes the reductions for it. We therefore give two times for UNICA, with and without the derivation of the DE. For four of the seven families, UNICA is clearly faster in total (column ``Ratio''), and more than an order of magnitude faster in solving alone. For the two families with a massive top quark, it is less than twice as fast. There AMFlow can add the auxiliary mass to propagators that are already massive, which avoids a new scale and may explain the difference. For the hexagon, UNICA is only slightly faster. Integrals with many singular points are in principle harder for UNICA: on a single line, the DE has 201 real singular points for the hexagon and 56 for Higgs plus jet with a top-quark mass. UNICA recognizes at negligible cost which of them give no conditions (Appendix~\ref{app:impl}); this leaves 114 and 24. For the hexagon, 41 of the 114 suffice (Appendix~\ref{app:ext}).

Note that we used a single value of $\eps$, which takes less time; for several values, dedicated strategies may help either method. The methods scale differently with the number of digits. In a Monte Carlo integration, as in feyntrop, each further digit costs a factor of 100 in run time, which limits this method in practice to a handful of digits. In contrast, the run time of UNICA and AMFlow grows only polynomially with the number of digits.

\sect{Discussion}
Two general properties at the singular points of the DE determine the Feynman integrals of a family up to a few constants. For the families of Fig.~\ref{fig:graphs}, only the normalization remains. The DE need not be canonical, and separately computed boundary values are no longer needed. 

The conditions relate each integral to those of its subsectors. This recursive structure is reminiscent of positive geometries, whose canonical forms are fixed by their residues on boundaries~\cite{Arkani-Hamed:2017tmz,Brown:2025jjg}. Related approaches also determine Feynman integrals from general relations, without boundary values: from linear relations in the auxiliary mass~\cite{Liu:2022mfb}, from positivity~\cite{Zeng:2023jek}, and from the Stieltjes property~\cite{Ditsch:2025rdx,Brochet:2026zod}. The Landau bootstrap fixes an ansatz of functions from the behavior at singular points~\cite{Hannesdottir:2024hke}. Analyticity also constrains the reduction to basis integrals~\cite{Li:2026vyh}. It will be interesting to establish under which assumptions the local properties determine Feynman integrals in general.

\textit{Acknowledgements.}
Funded by the European Union (ERC, UNIVERSE PLUS, 101118787). Views and opinions expressed are however those of the author only and do not
necessarily reflect those of the European Union or the European Research Council Executive Agency. Neither the European Union nor the granting authority can be
held responsible for them.
We thank the authors of Ref.~\cite{Liu:2026bml} for sharing their differential equation matrices with us prior to publication. We thank Adolfo Hilario-Garcia and Simone Zoia for feedback on the manuscript.
Claude (Anthropic) and ChatGPT (OpenAI) were used for code, calculations, analytic arguments, figures and editing. The author takes full responsibility.

\textit{Data availability.} The code is available at Ref.~\cite{UNICAcode}. The six-particle matrices are from Ref.~\cite{Liu:2026bml}.

\bibliography{unica_refs}

\appendix
\setcounter{secnumdepth}{1}
\begin{figure*}[t]
\centering
\definecolor{coff}{HTML}{1F5FA8}\definecolor{cma}{HTML}{C0392B}\definecolor{cmb}{HTML}{D98200}
\begin{tikzpicture}[font=\small,line cap=round,line join=round,thin/.style={line width=0.8pt},offl/.style={coff,line width=2.1pt},ma/.style={cma,line width=1.8pt},mb/.style={cmb,line width=1.8pt},halo/.style={white,line width=4.5pt,line cap=butt}]
\draw[thin] (-0.796,-0.696)--(0.796,-0.696)--(0.796,0.696)--(-0.796,0.696)--(-0.796,-0.696);
\draw[thin] (0.159,0.696)--(-0.796,-0.557);
\draw[halo] (-0.298,0.151)--(-0.147,0.239);
\draw[thin] (-0.796,-0.139)--(0.637,0.696);
\draw[offl] (-0.796,0.696)--(-1.144,0.975);
\draw[thin] (-0.796,-0.696)--(-1.144,-0.975);
\draw[offl] (0.796,0.696)--(1.144,0.975);
\draw[thin] (0.796,-0.696)--(1.144,-0.975);
\node at (0.00,-1.38) {(a)~123};
\draw[thin] (3.554,-0.696)--(5.146,-0.696)--(5.146,0.696)--(3.554,0.696)--(3.554,-0.696);
\draw[thin] (3.554,0.000)--(5.146,0.000);
\draw[halo] (4.350,-0.199)--(4.350,0.199);
\draw[thin] (4.350,-0.696)--(4.350,0.696);
\draw[offl] (3.554,0.696)--(3.206,0.975);
\draw[thin] (3.554,-0.696)--(3.206,-0.975);
\draw[thin] (5.146,0.696)--(5.494,0.975);
\draw[thin] (5.146,-0.696)--(5.494,-0.975);
\node at (4.35,-1.38) {(b)~371};
\draw[ma] (8.685,0.975)--(7.769,0.480);
\draw[ma] (7.769,0.480)--(7.769,-0.480);
\draw[ma] (7.769,-0.480)--(8.685,-0.975);
\draw[thin] (7.769,0.480)--(7.361,0.829);
\draw[thin] (7.769,-0.480)--(7.361,-0.829);
\draw[ma] (8.685,0.975)--(9.602,0.000);
\draw[ma] (9.602,0.000)--(8.685,-0.975);
\draw[offl] (9.602,0.000)--(10.039,0.000);
\draw[thin] (8.685,0.975)--(8.685,0.000);
\draw[thin] (8.685,0.000)--(8.685,-0.975);
\draw[thin] (8.685,0.000)--(9.093,0.000);
\node at (8.70,-1.38) {(c)~86};
\draw[thin] (13.119,0.920)--(12.391,0.618);
\draw[thin] (12.391,0.618)--(12.116,0.000);
\draw[thin] (12.116,0.000)--(12.391,-0.618);
\draw[thin] (12.391,-0.618)--(13.119,-0.920);
\draw[offl] (12.391,0.618)--(12.061,0.975);
\draw[thin] (12.116,0.000)--(11.732,0.000);
\draw[thin] (12.391,-0.618)--(12.061,-0.975);
\draw[thin] (13.119,0.920)--(13.984,0.453);
\draw[ma] (13.984,0.453)--(13.984,-0.453);
\draw[thin] (13.984,-0.453)--(13.119,-0.920);
\draw[ma] (13.984,0.453)--(14.368,0.783);
\draw[ma] (13.984,-0.453)--(14.368,-0.783);
\draw[thin] (13.119,0.920)--(13.119,-0.920);
\node at (13.05,-1.38) {(d)~133};
\draw[thin] (1.033,-3.816)--(3.317,-3.816)--(3.317,-2.484)--(1.033,-2.484)--(1.033,-3.816);
\draw[thin] (1.794,-3.816)--(1.794,-2.484);
\draw[thin] (2.556,-3.816)--(2.556,-2.484);
\draw[thin] (1.033,-2.484)--(0.700,-2.217);
\draw[thin] (1.033,-3.816)--(0.700,-4.083);
\draw[offl] (3.317,-2.484)--(3.650,-2.217);
\draw[offl] (3.317,-3.816)--(3.650,-4.083);
\node at (2.17,-4.53) {(e)~150};
\draw[thin] (5.358,-2.534)--(6.855,-2.534)--(7.692,-2.534)--(6.855,-3.766)--(5.358,-3.766)--(5.358,-2.534);
\draw[thin] (6.107,-2.534)--(6.107,-3.766);
\draw[halo] (7.148,-2.965)--(7.399,-3.335);
\draw[thin] (6.855,-2.534)--(7.692,-3.766)--(6.855,-3.766);
\draw[offl] (5.358,-2.534)--(5.050,-2.287);
\draw[offl] (5.358,-3.766)--(5.050,-4.013);
\draw[thin] (7.692,-2.534)--(8.000,-2.287);
\draw[thin] (7.692,-3.766)--(8.000,-4.013);
\node at (6.52,-4.53) {(f)~195};
\draw[thin] (11.651,-3.150)--(11.263,-2.478)--(10.487,-2.478)--(10.099,-3.150)--(10.487,-3.822)--(11.263,-3.822)--(11.651,-3.150);
\draw[offl] (11.651,-3.150)--(12.000,-3.150);
\draw[offl] (11.263,-2.478)--(11.438,-2.175);
\draw[offl] (10.487,-2.478)--(10.312,-2.175);
\draw[offl] (10.099,-3.150)--(9.750,-3.150);
\draw[offl] (10.487,-3.822)--(10.312,-4.125);
\draw[offl] (11.263,-3.822)--(11.438,-4.125);
\node at (10.88,-4.53) {(g)~57};
\end{tikzpicture}
\caption{Benchmark families, with their numbers of basis integrals. Blue legs are off-shell. Red lines are massive. Families of Table~\ref{tab:times}: (a) and (c)--(g); (a) and (f) are new. (b)~Integrals of Ref.~\cite{Gehrmann:2026mln}.}
\label{fig:bench}
\end{figure*}
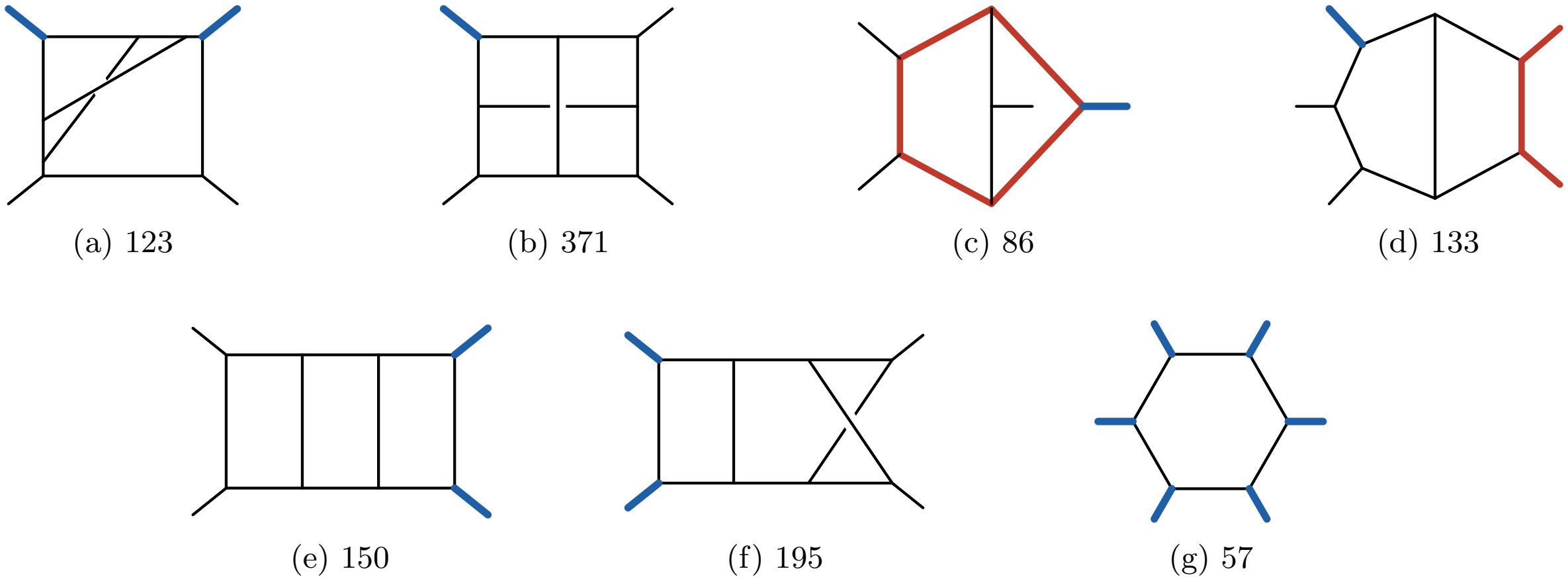

\section{Implementation}
\label{app:impl}
The program is written in Python. The user supplies the matrix $A$, the value $\eps_0$, the base point and, optionally, known integrals. In Step~1, FLINT~\cite{flint} finds the singular points with exact polynomial algebra. The program then computes, still before Step~2, how many conditions each singular point gives. This number follows from the first terms of the expansion of $A$ at $x_k$. It is obtained by linear algebra modulo a large prime, at negligible cost, and points that give no conditions are left out. For the 245 integrals of Fig.~\ref{fig:graphs}(c), this leaves ten of 37 points. The remaining points are independent of each other and are treated in parallel.

In Steps~2 and~3, the DE is solved by power series. Programs for this purpose exist~\cite{Pozzorini:2005ff,Lee:2017qql,Moriello:2019yhu,Hidding:2020ytt,Armadillo:2022ugh,Prisco:2025wqs}. They are designed to transport one solution from known boundary values. Here the boundary values are the unknowns. We need the full $N\times N$ matrices $T_k$ and $M_k$, to many digits and at a fixed $\eps_0$, and therefore use our own series code. It is based on the high-precision arithmetic of Arb~\cite{Johansson:2017arb}, and it estimates the truncation and rounding errors. NumPy~\cite{Harris:2020xlr}, SciPy~\cite{Virtanen:2019joe} and mpmath~\cite{mpmath} are used for the linear algebra. The assignment of $(a,b)$ to $\mu$ in Step~3 could fail only if two pairs gave the same phase. The program tests this for all pairs in a finite range, and it stops if an exponent does not fit. One then chooses another $\eps_0$. The rank in Step~5 needs the conditions from all points at the same base point $z_0$.

\section{Further improvements and extensions}
\label{app:ext}
The main text presents the algorithm in its simplest form. Of the following improvements and extensions, the first two are already in use here; we plan to include the third in a future version of the public code.
\begin{itemize}
\item \textit{DE on lines only.} The DE need not be known in all variables. Deriving it directly on the chosen lines, by reduction at numerical values of the other variables and of $\eps$, is much cheaper. The singular points on the line follow from this DE; Landau analysis can provide them independently, and shows where Property 1 applies~\cite{Mizera:2021icv,Fevola:2023kaw,Fevola:2023fzn,Dlapa:2023cvx,He:2024fij,Correia:2025yao,Caron-Huot:2024brh}.
\item \textit{Fewer singular points.} Besides the points without conditions, one can leave out points that only repeat conditions of others. For the 245 integrals of Fig.~\ref{fig:graphs}(c), five of the ten points suffice. An option of the program selects such points in advance: it solves the DE first in double precision, and only the selected points are then computed to high precision. If more constants than expected are left free, the remaining points are computed as well. This option was used for some of the benchmarks in Table~\ref{tab:times}.
\item \textit{Linear propagators.} Property 1 also holds for the linear propagators of Wilson lines. For the three-loop soft anomalous dimension of three Maldacena--Wilson lines in $\mathcal{N}=4$ super Yang--Mills theory~\cite{Henn:2026softAD} (see also Ref.~\cite{Qin:2026fxk}), it fixed 3923 basis integrals in 202 families, up to one to five constants per family. Property 2 can be adapted as well: one has to analyze the corresponding Feynman parametrization, with linear propagators, to determine which exponents are allowed. The sign of $a$ is then reversed: where two lines coincide, we find that terms with $a>0$ occur and terms with $a<0$ are absent. In this form it provides consistency checks.
\end{itemize}

\section{A one-loop example}
\label{app:bubble}
We illustrate the algorithm for a one-loop integral; see Chapter~4 of Ref.~\cite{Badger:2023eqz} for more details. We consider the bubble integral with one propagator of mass $m$ and one massless propagator, in $D=2-2\eps$ dimensions,
\begin{equation}
\label{eq:bubbledef}
\begin{split}
B&=\int\!\frac{\dd^Dk}{i\pi^{D/2}}\,\frac{1}{(m^2-k^2)\,\bigl[-(k+p)^2\bigr]}\\
 &=\Gamma(1+\eps)\int_0^1\!\dd\alpha\,\bigl[\alpha\,\bigl(1-x(1-\alpha)\bigr)\bigr]^{-1-\eps} ,
\end{split}
\end{equation}
with $x=p^2/m^2$ and $m^2=1$. The integral converges for $-1<\eps<0$. The upper limit comes from the infrared region, where the momentum of the massless line vanishes, and the lower one from the ultraviolet region. The Euclidean region is $x<1$, and $x=1$ is the threshold.

\begin{figure}[t]
\centering
\begin{tikzpicture}[font=\footnotesize,line cap=round,>=Stealth]
\definecolor{ugreen}{HTML}{12806A}\definecolor{ufill}{HTML}{DCE6F2}
\fill[pattern=north east lines,pattern color=black!55] (-3.6,-0.1) rectangle (1.9,0.1);
\draw[->] (-3.6,0)--(4.0,0) node[below=1pt] {$x$};
\draw[ugreen,line width=1.1pt] (-2.9,0)--(-0.83,0) arc[start angle=180,end angle=0,radius=0.23]--(1.67,0) arc[start angle=180,end angle=0,radius=0.23]--(3.3,0);
\fill[black] (-0.6,0) circle (2.2pt); \draw[black,fill=white,line width=0.7pt] (1.9,0) circle (2pt);
\node[diamond,draw=black,fill=white,line width=0.7pt,inner sep=0pt,minimum size=6.5pt] at (-2.9,0) {}; \node[below=3pt] at (-2.9,0) {$z_0$};
\node[above=8pt] at (-0.6,0) {$x=0$}; \node[above=8pt] at (1.9,0) {$x=1$};
\node[below=5pt,align=center] at (-0.6,0) {exponents $0,\ \eps$\\forbids $\eps$}; \node[below=5pt,align=center] at (2.1,0) {exponents $0,\,-1-2\eps$\\no condition};
\end{tikzpicture}
\caption{The line in $x$ for the one-loop example. Hatched: Euclidean region. Filled circle: a singular point that gives a condition. Open circle: one that gives none.}
\label{fig:line}
\end{figure}
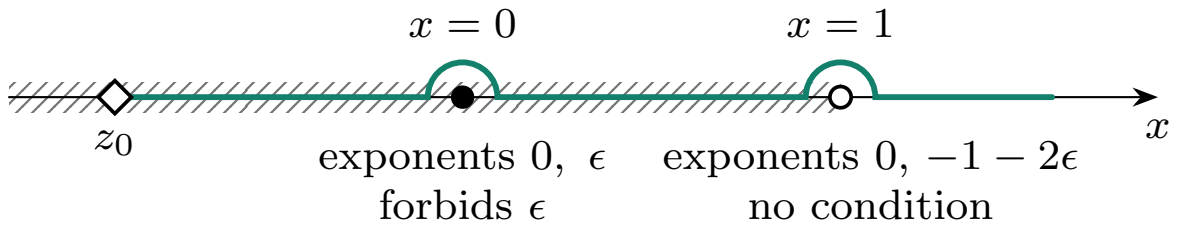

\textit{Differential equation.} The second basis integral is the tadpole with a squared propagator, $T=\Gamma(1+\eps)$. With $I=(T,B)^{\rm T}$,
\begin{equation}
\label{eq:bubblede}
\begin{split}
\frac{\dd I}{\dd x}&=\Bigl(\frac{A_0}{x}+\frac{A_1}{x-1}\Bigr)I ,\\
A_0&=\Bigl(\begin{smallmatrix}0&0\\1&\eps\end{smallmatrix}\Bigr),\; A_1=\Bigl(\begin{smallmatrix}0&0\\-1&-1-2\eps\end{smallmatrix}\Bigr) .
\end{split}
\end{equation}
The first row states that $T$ is constant. The finite singular points are $x=0$ and $x=1$ (Fig.~\ref{fig:line}). The exponents are the eigenvalues of the matrices in front of the poles: $0$ and $\eps$ at $x=0$, and $0$ and $-1-2\eps$ at $x=1$.

\textit{General solution.} The solution of the DE is
\begin{equation}
\label{eq:bubble}
\begin{split}
B&=-\frac{T}{\eps}\;{}_2F_1(1,1+\eps;1-\eps;x)+c\,h(x) ,\\
h(x)&=x^{\eps}\,(1-x)^{-1-2\eps} ,
\end{split}
\end{equation}
with a free constant $c$. At $x=0$ the term $h$ has $a=1$, and Property 2 forbids it. This sets $c=0$ and leaves the normalization $T$ as the only free constant. Since $x=0$ lies in the Euclidean region, Property 1 gives the same relation. At the threshold the singular term has $a=-2$, which is allowed.

\textit{The projector.} The solution~\eqref{eq:bubble} is not needed. On the circle $|x|=r<1$, Eq.~\eqref{eq:monomat} gives $M=H(r)\,e^{2\pi iA_0}H(r)^{-1}$, with $H$ analytic and $H(0)=\mathds{1}$. The eigenvalues are $1$ and $\mu=e^{2\pi i\eps}$. The projector~\eqref{eq:proj} is
\begin{equation}
P_{1,0}=\frac{M-\mathds{1}}{\mu-1}=\begin{pmatrix}0&0\\f(r)/\eps&1\end{pmatrix} ,
\end{equation}
with $f(r)={}_2F_1(1,1+\eps;1-\eps;r)$. The condition $P_{1,0}\,I=0$ at $x=r$ reads $B=-T f(r)/\eps$, as in Eq.~\eqref{eq:bubble} at $c=0$.

\textit{Why the sheet matters.} In a cut integral, some propagators $1/(q^2-m^2)$ are replaced by delta functions $\delta(q^2-m^2)$. It satisfies the same DE, with integrals that lack a cut propagator set to zero. If both propagators of the bubble are cut, $T$ drops out, and the cut is proportional to $h$. It has a term with $a>0$. Property 2 thus holds for the Feynman integral on the physical sheet, but not for every solution of the DE. The difference of $B$ above and below the real axis for $x>1$ is such a cut,
\begin{equation}
{\rm Disc}\,B=-2i\sin(\pi\eps)\,T\,\frac{\Gamma(-\eps)^2}{\Gamma(-2\eps)}\,x^{\eps}(x-1)^{-1-2\eps} .
\end{equation}
A path that passes $x=1$ above and returns below the axis adds a multiple of $h$, a forbidden term at $x=0$. The property is also restricted to finite points: at $x=\infty$ the bubble has a term with $a=1$.

\end{document}